\documentclass[aps, 
prl, 
reprint, 
twocolumn,
superscriptaddress,
amsmath, 
amssymb]{revtex4-2}

\makeatletter
\def\doauthor#1#2#3{%
  \ignorespaces#1\unskip
  \begingroup
   #3%
  \@if@empty{#2}{\endgroup{}{}}{\endgroup{\comma@space}{}\frontmatter@footnote{#2}}%
  \@listcomma\space \@listand
}%
\makeatother

\usepackage[utf8]{inputenc}
\usepackage{graphicx}% Include figure files
\usepackage{dcolumn}% Align table columns on decimal point
\usepackage{bm}% bold math
\usepackage{siunitx}
\DeclareSIUnit\Molar{\textsc{m}}
\DeclareSIUnit\molar{\textsc{m}}
\usepackage[colorlinks=true,allcolors=blue]{hyperref}% add hypertext capabilities
\usepackage{xcolor}

\usepackage{float}

\usepackage[thinc]{esdiff}
\begin{document}

\title{Controlling fiber network structure and dynamics with active fluid}

\author{Sattvic Ray\textsuperscript{*}}
\affiliation{Department of Physics, University of California,
Santa Barbara, Santa Barbara, California 93106, USA}
\affiliation{Center for Living Systems,
University of Chicago, Chicago, IL 60637, USA}

\author{Nathan Tavakolian\textsuperscript{*}}
\affiliation{Department of Physics, University of California,
Santa Barbara, Santa Barbara, California 93106, USA}

\author{Reef Sweeney\textsuperscript{*}}
\affiliation{Department of Physics, University of California,
Santa Barbara, Santa Barbara, California 93106, USA}
\affiliation{Department of Physics, University of California,
Berkeley, CA 94720}

\author{Zvonimir Dogic\textsuperscript{†}}
\affiliation{Department of Physics, University of California,
Santa Barbara, Santa Barbara, California 93106, USA}
\affiliation{Interdisciplinary Quantitative Biosciences,
University of California, Santa Barbara, CA 93106, USA}

\begin{abstract}
Active stresses generated by a microtubule-based active fluid assemble and restructure a passive network composed of actin filaments crosslinked by fascin. We study how molecular parameters, namely, the passive crosslinker and active motor, control the active assembly pathway and the final network architecture and dynamics. At low crosslinker concentration, active flows bundle isolated filaments, weaving them into a heterogeneous network after a well-defined induction time. Increasing crosslinker concentration yields finer meshworks whose activity-induced strains are coherent over increasingly larger scales, eventually generating system-sized global oscillations. Below a critical motor concentration, extensile microtubule bundles are arrested by the actin meshwork, failing to develop chaotic flows. Increasing motor concentration generates larger active stresses, which reconfigure local structure and generate more heterogeneous networks. These results demonstrate how active extensile stresses assemble fiber networks with unique structures and actuate their dynamics.

\vspace{1ex}\noindent\textsuperscript{*}These authors contributed equally to this work.

\vspace{1ex}\noindent\textsuperscript{†} Email: zdogic@physics.ucsb.edu

\end{abstract}

\maketitle

Equilibrium self-assembly, driven by thermal fluctuations, generates complex structures. However, the range of accessible final states is constrained by kinetic traps~\cite{nykypanchuk_dna-guided_2008, douglas_self-assembly_2009,jacobs_rational_2015,wei_hierarchical_2024, whitelam_statistical_2015}, and the resulting material is static rather than dynamic. One can expand the range of accessible structures and dynamical behaviors by using non-equilibrium stresses to drive active assembly of soft materials~\cite{aubret_metamachines_2021, grober_unconventional_2023, berezney_active_2026, levanon_active-flow-driven_2026}. Cells provide prototypical examples of active assembly. Living matter uses force-generating molecular processes to generate structures and materials that continuously turn over, rapidly reconfigure, robustly self-heal, and persistently move~\cite{needleman_fast_2010, theriot_actin_1991, brugues_physical_2014}. Active assembly introduces new control variables, such as the magnitude and spatiotemporal properties of fluctuating active stresses, which expand the manifold of accessible assembly outcomes. For example, embedding actin filaments and their crosslinkers in a microtubule-based active fluid generates a plethora of shapes, structures, and dynamical states~\cite{berezney_active_2026}. The rational design of active assembly, however, requires connecting the target outcome to the properties of the microscopic constituents and the active drive. 

In general, Newton’s third law dictates that active stresses are balanced by viscoelastic stresses exerted by the passive medium. This balance controls the outcome of the active assembly process. We systematically vary active and passive stresses to elucidate how they influence the kinetic pathways of assembly as well as the final structure and dynamics. We independently tune the viscoelasticity of the passive actin network and the stress of the microtubule (MT) active fluid. Crosslinkers control the passive stresse in the actin network and determine whether the fiber network undergoes a gradual coarsening or a sharp percolation after an induction time. Tuning active stresses revealed two distinct pathways of network restructuring. At low activity, MT bundles remained enmeshed in the actin network, causing it to buckle out of plane. In contrast, at high activity, MTs decoupled from the actin network and underwent an in-plane bend instability before developing chaotic steady-state flows. These observations demonstrate how extensile active stresses can imprint rich structure and dynamics into fiber networks.   

\begin{figure}
    \centering
    \includegraphics[width=0.4\textwidth]{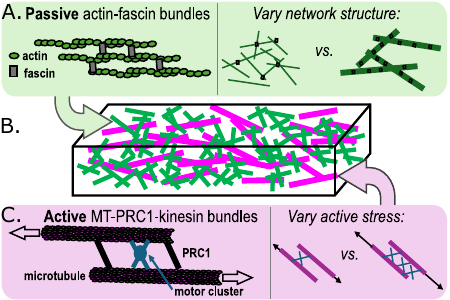}
    \caption{\textbf{Composition of the passive-active network.} (A) Passive fiber network comprised of actin filaments and the actin crosslinker fascin. Higher fascin concentration results in thicker actin bundles that form a percolated network. (B) Interdigitated network of actin (green) and MT (magenta) bundles in the quasi-2D sample chamber before activation. (C) Active fluid comprised of MT filaments, the MT bundler PRC1, and kinesin-streptavidin motor clusters. The active stress in MT bundles increases with motor concentration, causing the bundles to extend faster.}
    \label{fig:schematic}
\end{figure}

Our composite system contained passive actin filaments crosslinked with fascin, and an active fluid consisting of MTs, the MT crosslinker PRC1, and kinesin-streptavidin (KSA) motor clusters (Fig.~\ref{fig:schematic}, SI). Monomeric actin was mixed with components of MT-based active fluid in the absence of ATP. Actin polymerized and bundled around preformed, quiescent MT bundles (Fig.~\ref{fig:schematic}B)~\cite{berezney_extensile_2022}. This uniform, interdigitated network remained static until the photocaged ATP was activated, which initiated active flows. Thereafter, KSA motors generated MT bundle extension, which in turn drove large-scale autonomous fluid flows~\cite{sanchez_spontaneous_2012}. For typical KSA concentrations, MT fluids generated active extensile stresses on the order of $\sim$1-\SI{10}{\milli\pascal}~\cite{gagnon_shear-induced_2020, adkins_dynamics_2022}. Importantly, the actin and MT components did not interact biochemically, but only through steric interactions and hydrodynamic flows.

In the presence of the crosslinker fascin, actin filaments assemble into elastic networks whose morphological diversity is constrained by thermal fluctuations~\cite{tseng_micromechanics_2001, foffano_dynamics_2016, cyron_equilibrium_2013}. As the active network forms, its stiffness increases, thereby reducing the thermal motion that could lead to further assembly. The assembly process eventually terminates, limiting the range of final network morphologies. At low fascin concentrations, actin filaments are either entangled or crosslinked into a fine mesh that cannot be resolved with optical microscopy~\cite{berezney_active_2026}. At sufficiently high concentrations, fascin crosslinks actin filaments into bundles. In turn, such bundles connect into a globally percolated fiber network~\cite{tseng_micromechanics_2001, lieleg_mechanics_2007, shin_cooperativity_2009, jansen_mechanism_2011, winkelman_fascin-_2016, gong_fascin_2025, cyron_equilibrium_2013}. 

\begin{figure}
    \centering
    \includegraphics[width=0.5\textwidth]{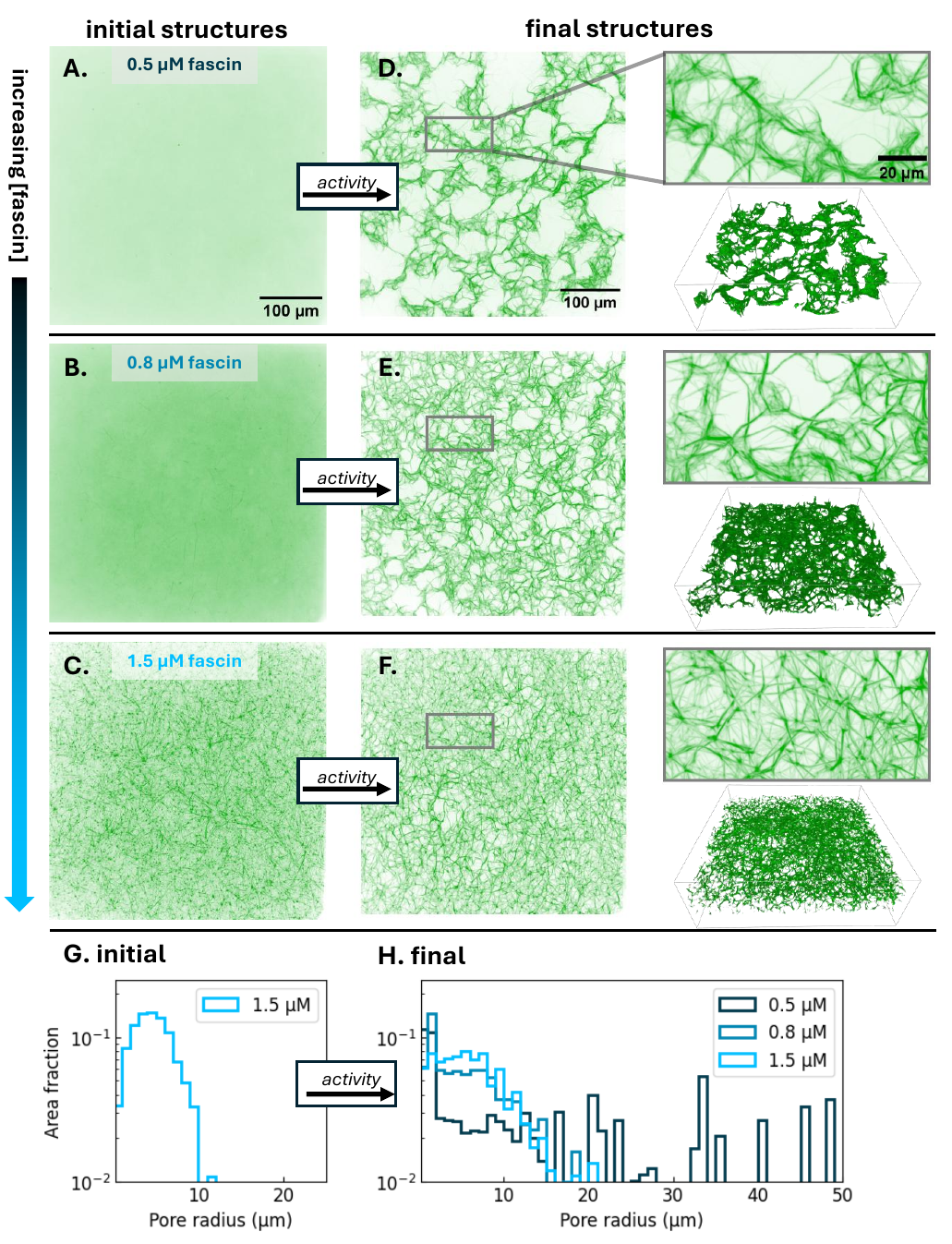}
    \caption{Fascin-dependent final structures. (A, B, C) Maximum intensity z-projection of initial structures over a range of fascin concentrations. (D, E, F) Final structures for the same samples, including maximum intensity z-projection (left), zoomed-in snapshot of projection (top right), and 3D rendering (bottom right) for each. (G) Pore size distribution for the bundled actin network before activation. (H) Pore size distributions for actively assembled actin networks. To emphasize large pores, the distributions are weighted by the area fraction of each pore.}
    \label{fig:fascin-final-structures}
\end{figure}

In our experiments, at low fascin concentration ($\leq$ 0.5 \textmu M), actin filaments remained uniformly dispersed (Fig.~\ref{fig:fascin-final-structures}A). Once activated, the chaotic MT-kinesin fluid flows lifted the thermal constraints of actin-fascin assembly. Active flows stirred actin filaments, generating their collisions and driving irreversible fascin-mediated bundling. After several hours, the initially unbundled actin suspension transformed into a globally percolated network of bundled filaments (Fig.~\ref{fig:fascin-final-structures}D). At 0.8 \textmu M fascin, the initial self-assembled solution exhibited a coexistence of unbundled and bundled actin (Fig.~\ref{fig:fascin-final-structures}B, Fig.~\ref{fig:supp-fig-1}). Similar to the initially unbundled case, the active fluid subsequently caused bundles to merge, generating a percolated network (Fig.~\ref{fig:fascin-final-structures}E). At 1.5 \textmu M fascin, actin was bundled and crosslinked prior to initiation of active flows (Fig.~\ref{fig:fascin-final-structures}C. In this case, activity restructured the network to have thicker bundles separated by larger pores (Fig.~\ref{fig:fascin-final-structures}F). 

We quantified the network structures before and after activity by measuring the pore size distribution. Before activation, the 1.5 \textmu M fascin network contained pores up to 10 \textmu m in diameter, with a peak around 5 \textmu m (Fig.~\ref{fig:fascin-final-structures}G). For lower fascin concentration samples, the initial mesh was too fine to allow for the measurement of pore size distribution. Active restructuring increased pore sizes of the 1.5 \textmu M fascin network, which were now up to 20 \textmu m in diameter (Fig.~\ref{fig:fascin-final-structures}H). The samples with lower fascin concentrations exhibited similar or wider pore size distributions after active restructuring. Strikingly, the pores of the 0.5 \textmu M fascin network exhibited a nearly flat distribution up to length scales of $\sim$50 \textmu m, in contrast to the peaked pore size distributions typically observed in reconstituted self-assembled systems of actin and crosslinker~\cite{grooman_morphology_2012, cavanna_quantification_2021}. We measured the pore size distribution of an analogous sample over a much larger field of view, and observed a nearly flat distribution up to pores of radius $\sim$100 \textmu m (Fig.~\ref{fig:supp-fig-2}). Thus, active assembly generated actin network morphologies that are not accessible with conventional methods.

\begin{figure}[]
    \centering
    \includegraphics[width=0.5\textwidth]{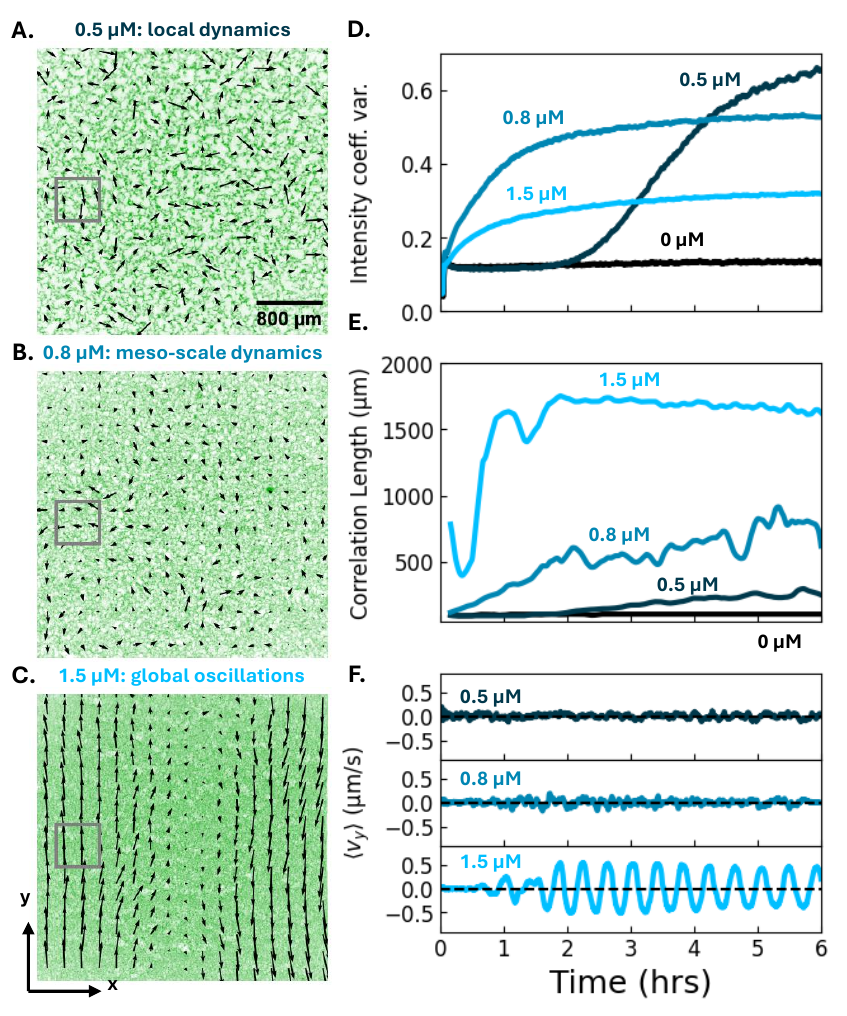}
    \caption{Fascin-dependent dynamics. (A)-(C) Velocity field snapshots for (A) \SI{0.5}{\micro\molar}, (B) \SI{0.8}{\micro\molar}, and (C) \SI{1.5}{\micro\molar} fascin. Arrow length is scaled with speed, and velocities are downsampled for visualization. (D) Intensity coefficient of variation (CV) in actin intensity (standard deviation divided by mean) across the entire field of view over time. (E) Velocity-velocity correlation length over time. (F) Mean y-component of the velocity over time, averaged across the grey region shown in (A)-(C).}
    \label{fig:fascin-dynamics}
\end{figure}

To gain insight into the dynamics of active network restructuring, we acquired low-magnification time-lapse images (Fig.~\ref{fig:fascin-dynamics}A, Movie 1). At each time point, the structural heterogeneity was quantified with the intensity coefficient of variation (Fig.~\ref{fig:fascin-dynamics}D), while the dynamic actuation was quantified with the correlation length of the actin velocity field (Fig.~\ref{fig:fascin-dynamics}E). The low-fascin sample, which was initially unbundled, exhibited chaotic flows similar to those of the active fluid for the first two hours after activation. During this period, both the structural heterogeneity and velocity length scale of the low-fascin sample were similar to those of the fascin-free sample (Fig.~\ref{fig:fascin-dynamics}D and E, dark blue lines). Thus, for dilute fascin, the actin filaments were initially fluidized by the active flows. Both the intensity variance and velocity correlation length increased rapidly ${\sim}2$ hours post-activation. The intensity variance increased almost seven-fold, indicating dramatic coarsening of actin bundles as filaments were brought together by active flows and crosslinked by fascin. Concomitantly, the velocity correlation length increased from ${\sim}100$ \textmu m (the correlation length of the active fluid) to ${\sim}200$ \textmu m, indicating that as actin filaments were woven into a network, they moved more coherently, culminating in steady-state floppy-like dynamics. The $ {\sim}2$ hour induction-like delay from activation to the appearance of structural and dynamical transformations suggests an intrinsic time scale emerging from the interactions of passive and active components.

Increasing fascin concentration altered both the initial self-assembled state and subsequent active remodeling of the actin network. At intermediate fascin concentration, the pre-activated actin formed a mixture of unbundled and bundled filaments. The actin intensity variance increased rapidly following activation (Fig.~\ref{fig:fascin-dynamics}D, medium blue line), reflecting immediate coarsening of actin bundles. Concomitantly, the velocity correlation length increased linearly for ${\sim}2$ hours until reaching a plateau of ${\sim}500$ \textmu m (Fig.~\ref{fig:fascin-dynamics}E, medium blue line). Thus, at intermediate fascin concentration, patches of the actin network moved coherently over larger distances than in the low-fascin sample (Fig.~\ref{fig:fascin-dynamics}B, Movie 1).

The high-fascin sample formed a well-connected network of actin bundles before active flows. Activity coarsened the network rapidly. However, the actin intensity variance only increased by $\sim 50 \%$, indicating less restructuring when compared to samples with less fascin. The velocity correlation length rapidly approached the system size of ${\sim}2$ mm. These system-sized dynamics corresponded to shear oscillations along the long axis of the sample chamber, denoted by the y-axis (Fig.~\ref{fig:fascin-dynamics}C, Movie 1)~\cite{berezney_active_2026}. The network reached a steady state in which the $v_y$ component of the velocity near the lateral sample edge oscillated periodically, in stark contrast to the disordered flows of the low-fascin samples (Fig.~\ref{fig:fascin-dynamics}F). We observed the same coarsening and oscillations in samples with 1.0 \textmu M fascin and 2.0 \textmu M fascin (Fig.~\ref{fig:supp-fig-3}). 

Taken together, these observations show that as actively-driven networks connected and coarsened over time, their dynamics became more spatially correlated. Moreover, the crosslinker concentration controlled the kinetic pathway through which the fiber network was remodeled. At intermediate to high crosslinker concentrations, the network underwent gradual coarsening, while at low crosslinker concentrations, an initial delay was followed by rapid coarsening. The final network heterogeneity was inversely correlated with initial configurations: active assembly drove the most homogeneous initial samples to the most heterogeneous final structures, illustrating how passive control knobs can assume new roles in active assembly.

\begin{figure}[]
    \centering
    \includegraphics[width=0.5\textwidth]{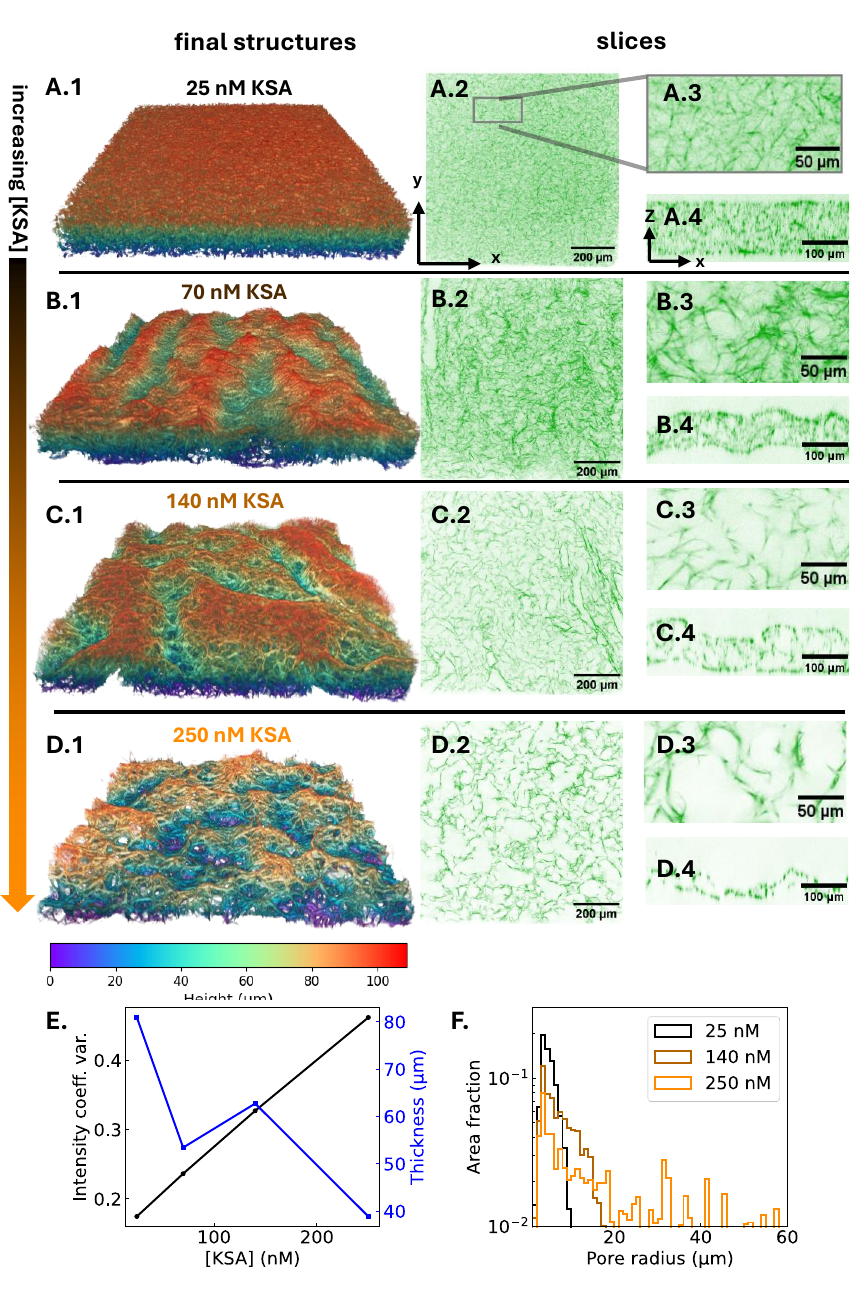}
    \caption{Motor-dependent final structures. (A.1-D.1) 3D renderings, (A.2-B.2) xy-slice, and (A.3-C.3) xz-slice of final actin structures across a range of motor concentrations. (E) Black: intensity coefficient of variation (CV) in actin fluorescence intensity of final samples. Blue: thickness of final networks averaged across the field of view. (F) Pore size distributions of final actin networks, weighted by pore area.}
    \label{fig:ksa-final-structures}
\end{figure}

Next, we investigated how the magnitude of active stress controlled actin network restructuring. Active stress increases with motor concentration~\cite{adkins_dynamics_2022}. We varied the KSA motor concentration from 25 to 250 nM, keeping the actin and fascin concentrations fixed at \SI{2.0}{\micro\molar} and \SI{1.0}{\micro\molar}, respectively. We chose the high-fascin regime, in which actin was highly crosslinked before sample activation. In the 25 nM KSA sample, the actin-fascin network exhibited minimal remodeling. In a final state, actin-fascin bundles formed a homogeneous fiber network that filled the sample chamber (Fig.~\ref{fig:ksa-final-structures}A.1-A.4). Pore sizes in the actin mesh were tightly distributed around 5-10 \textmu m (Fig.~\ref{fig:ksa-final-structures}F, brown line).  In this limit, active stresses were too weak to restructure the passive network. Increasing the KSA concentration to 70 nM, the final actin network exhibited a spatially varying height field, reflecting an out-of-image-plane bend pattern frozen into the structure (Fig.~\ref{fig:ksa-final-structures}B.1). The actin bundles were visibly more heterogeneous (Fig.~\ref{fig:ksa-final-structures}B.2, B.3), and the network contracted from the top and bottom surface (Fig.~\ref{fig:ksa-final-structures}B.4). As 140 nM and 250 nM KSA concentration, the final network became increasingly heterogeneous and membrane-like (Fig.~\ref{fig:ksa-final-structures}C.1-C.4, D.1-D.4). 

To quantify how active stress generated different network structures, we measured the intensity coefficient of variation, thickness, and pore size distribution of the final networks. The intensity variation of the actin-fascin network increased linearly with KSA concentration (Fig.~\ref{fig:ksa-final-structures}E, black line), reflecting increased structural heterogeneity. The final thickness of the network decreased with KSA concentration(Fig.~\.ref{fig:ksa-final-structures}E, blue line), suggesting that stronger active stresses more effectively compacted the network into a thin membrane. At the lowest KSA concentration (25 nM), the final pore size distribution was narrowly peaked at ${\sim}5$ \textmu m. The distribution widened with increasing KSA concentration (Fig.~\ref{fig:ksa-final-structures}F). Similar to decreasing fascin concentration, increased activity generated more heterogeneous networks.  In both cases (high KSA and low fascin), active stress dominated passive stiffness and was able to reconfigure the initial network more dramatically.  

\begin{figure}[]
    \centering
    \includegraphics[width=0.5\textwidth]{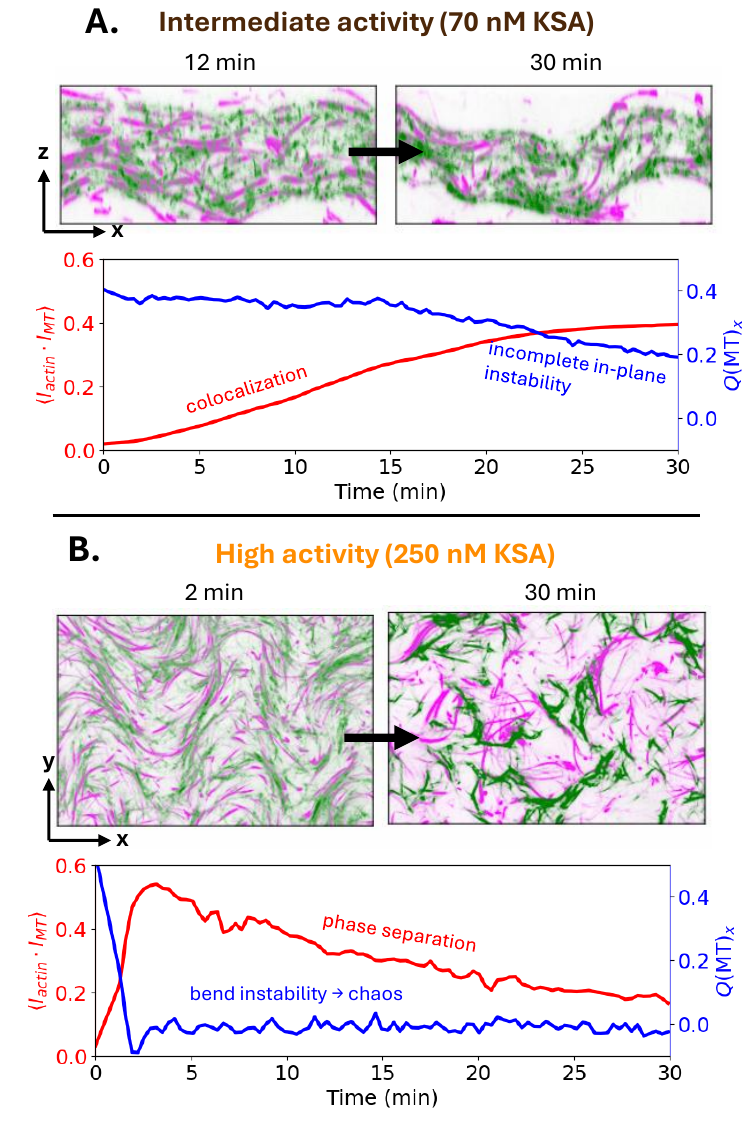}
    \caption{Motor-dependent early-time dynamics. (A) Snapshots of MT (magenta) and actin (green) bundles in a sample prepared with 70 nM KSA. Left column: 12 min. Right column: 30 min. Top row: top view. Bottom row: side view. (B) Same quantities for a sample prepared with 250 nM KSA. Left column: 2 min. Right column: 30 min. (C) Cross-correlations of fluorescence intensity between MT and actin bundles. (D) Alignment of MT nematic order with the x-axis. (E) Thickness of actin network relative to its initial value.}
    \label{fig:ksa-dynamics}
\end{figure}

To understand how interactions between MT and actin drove active assembly, we imaged both components at high spatiotemporal resolution. The MT dynamics revealed two distinct activity-dependent restructuring pathways. Below critical activity (70 nM KSA), MT bundles remained enmeshed and largely immotile in the actin network, even as the composite structure contracted into a thick sheet (Fig.~\ref{fig:ksa-dynamics}A, Movie 2). To quantify the colocalization of MT and actin bundles during this process, we measured the cross-correlation between the MT and actin fluorescence intensities at each time point. The intensity cross-correlation increased monotonically in the 30 minutes after sample activation (Fig.~\ref{fig:ksa-dynamics}A, red line), demonstrating that MT and actin bundles became increasingly colocalized. 

Bundled MTs are flow-aligned as the initial sample is loaded into the rectangular chamber. In contrast, actin is initially monomeric and polymerizes into randomly oriented filaments and/or bundles before activation. To understand how MT bundles rotated when enmeshed in the actin-fascin network, we measured the average MT alignment with the $x$-axis after activation (Fig.~\ref{fig:ksa-dynamics}A, blue line). Intriguingly, MT bundles remained largely aligned with the initial axis of flow alignment (blue line), indicating that the typical active nematic bend instability in the $x$-$y$ plane did not proceed to completion. Instead, the MTs and actin developed a wrinkle-like pattern in the $z$-direction (Fig.~\ref{fig:ksa-final-structures}B.1) with a well-defined wavelength over the first 30 minutes following activation (Fig.~\ref{fig:supp-fig-4}, Movie 4). 

At high activity (250 nM KSA), the fiber network underwent a different structural evolution. Initially, the sample exhibited an in-plane bend instability, which on longer timescales evolved into chaotic structure and flows (Fig.~\ref{fig:ksa-dynamics}B, Movie 2). In contrast to the low-activity sample, MTs and actin in the high-activity sample colocalized rapidly in the first five minutes, then proceeded to slowly decorrelate (Fig.~\ref{fig:ksa-dynamics}B, red line). During the second stage, actin became increasingly concentrated in dense clusters separated by large vacuous regions in which MTs underwent chaotic motion (Fig.~\ref{fig:ksa-dynamics}B, right). MT alignment with the $x$-axis decreased rapidly within the first few minutes and thereafter remained at negligible levels (Fig.~\ref{fig:ksa-dynamics}B, blue line). Before activation, the actin bundles in the network were randomly oriented. During this transient period following activation, the actin bundles colocalized with MTs (red line) and rotated with the bend instability (Movie 3). Subsequently, MTs opened up large pores in the actin network and underwent chaotic flow. At late times, MT and actin structures spatially decorrelated. Taken together, these measurements suggest that active stresses must exceed a threshold to restructure rigid fiber networks. Below the activity threshold, the active bend instability is suppressed, MTs remain caged in the passive meshwork, and co-contraction occurs. Above the activity threshold, the active nematic undergoes an in-plane bend instability, decouples from the actin mesh, and transitions to chaotic flows. 

In this work, we show how MT-generated flows provide diverse kinetic pathways to novel fiber network structures and dynamics. The competition between active and elastic stresses generated emergent structures that are inaccessible to thermal self-assembly. The emergent structures are also distinct from those generated by the contractile action of myosin motors on actin networks~\cite{mizuno_nonequilibrium_2007,soares_e_silva_active_2011, kohler_structure_2011,murrell_f-actin_2012,livne_self-assembled_2024}. Fascin and KSA motor concentration provided two independent experimental knobs. At low fascin, the actin network underwent a two-step assembly process. The activity-induced bundle formation was followed by network percolation after a well-defined induction time. The relationship between final structure, sample composition, and active drive requires further studies. Intriguingly, the maximum pore size is comparable to the active correlation length, which is set by the chamber thickness~\cite{chandrakar_confinement_2020,fan_effects_2021}. At high fascin, gradual coarsening enhances local density variations, resulting in more spatial variation than in thermally assembled networks. Tuning fascin revealed a finite range of concentrations in which the active stresses generate global oscillations. At low fascin concentration, the passive network lacks the elasticity required for coordinating active stresses over large distances. Meanwhile, at too high a fascin concentration, networks become too stiff to respond to active stresses. These observations suggest that the onset of oscillations may be coupled to the onset of rigidity in the actin networks~\cite{jacobs_generic_1995, broedersz_criticality_2011, alvarado_molecular_2013, sharma_strain-controlled_2016, chen_field_2024}. 

The early-time behavior provides insight into the competition between active and passive stresses and how they influence instabilities. Active fluids exhibit an in-plane active bend instability~\cite{tabony_spatial_1990,aditi_simha_hydrodynamic_2002,liu_microtubule_2006, martinez-prat_selection_2019, chandrakar_confinement_2020}. At lower ATP concentrations, kinesin clusters both generate active stresses and act as passive crosslinkers~\cite{gagnon_shear-induced_2020}. In this regime, one observes out-of-plane buckling instability ~\cite{senoussi_tunable_2019, strubing_wrinkling_2020}. The transition from out-of-plane to in-plane instability is controlled by the ratio of active stress to passive stiffness, and can be explained by linear stability analysis in an active nematic elastomer model~\cite{najma_competing_2022}. Intriguingly, we observed a similar transition from an out-of-plane instability to an in-plane instability by increasing the active stress in our actin-MT composite, despite potential nonlinear elasticity of the actin network at relatively low strain. This observation suggests that certain aspects of active fluid-fiber composites can be modeled by active elastomer theory. However, such models fail to predict how each component (actin, MT) evolves once they decouple~\cite{ronceray_fiber_2016, han_cell_2018, malakar_rectification_2026}. 

\section{Methods}

\subsection{Sample preparation}
The samples were prepared as described elsewhere~\cite{berezney_active_2026}. Actin was purified from rabbit muscle acetone powder (Pel-Freez), incubated with the non-hydrolyzable ATP analog AMP-PNP (Roche), and flash-frozen in small aliquots at a concentration of 90 \si{\micro\molar}. Lyophilized fascin (Cytoskeleton Inc.) was resuspended at 90 \si{\micro\molar} and also flash-frozen before use. Actin and fascin stocks were both stored in an ATP- and DTT-free G-buffer (2 \si{\milli\molar} HEPES, 0.1 \si{\milli\molar} CaCl$_2$, pH 7.5 with KOH). Actin was fluorescently labeled using lyophilized 488-Phalloidin (Thermo Fisher), which was dissolved in DMSO at 66 \si{\micro\molar} and stored at -20 $^\circ$C before use. \\

The active fluid consisted of microtubules (MTs), kinesin-streptavidin (KSA) motor clusters, and PRC1, as well as ATP fuel regeneration and oxygen-scavenging systems. Most components were stored in M2B buffer (80 \si{\milli\molar} PIPES, 2 \si{\milli\molar} MGCl$_2$, 1 \si{\milli\molar} EGTA, pH 6.8 with KOH). Tubulin from bovine brain (with 3\% of monomers labeled with Alexa Fluor 647 dye) was polymerized in the presence of GMPCPP in M2B and flash-frozen at a concentration of 8 mg/ml. Motor clusters were formed with biotin-K401 (expressed and purified from E. Coli) incubated with streptavidin tetramers in M2B at a molar ratio of 2:1, and stored at a concentration of 2 \si{\micro\molar} streptavidin. PRC1 was expressed and purified from E. Coli~\cite{chandrakar_engineering_2022, subramanian_insights_2010} and stored at a concentration of 16 \si{\micro\molar}. NPE-caged ATP (ThermoFisher), a light-activated analog of ATP, was diluted to a concentration of 50 \si{\milli\molar} and stored at -20 $^\circ$C. The ATP regeneration system consisted of Pyruvate Kinase/Lactic Dehydrogenase (PK/LDH, Sigma-Aldrich), and Phospho(enol)pyruvic acid monopotassium salt (PEP, Beantown). The oxygen-scavenging system consisted of glucose, glucose oxidase, glucose catalase, and DTT. \\

The following components were kept at the same final concentrations in both the fascin and KSA concentration sweeps: 
\begin{itemize} 
\item actin: 2 \si{\micro\molar} 
\item MT: 1.2 mg/ml
\item PRC1: 0.4 \si{\micro\molar}
\item 488-phalloidin: 0.7 \si{\micro\molar}
\item caged ATP: 2 \si{\milli\molar}
\item PK/LDH (assuming stock concentration of 800 units/ml): 21 units/ml 
\item glucose: 2.7 mg/ml
\item glucose oxidase: 0.22 mg/ml 
\item catalase: 0.04 mg/ml 
\item DTT: 5.4 \si{\milli\molar} 
\item MgCL2: 5.1 \si{\milli\molar} 
\end{itemize}
In the fascin concentration sweep, the final PEP concentration was 21 \si{\milli\molar}, while that in the KSA concentration sweep was 30 \si{\milli\molar}. \\

\textit{Fascin dilution series:} Fascin stock was diluted in G-buffer to concentrations of 0, 3, 4.5, 6, 9, AND 12 \si{\micro\molar}. G-actin was diluted in G-buffer to 12 \si{\micro\molar}. Subsequently, equal volumes of diluted fascin and G-actin were combined. A premix of all other components was prepared; this premix was then combined with the actin-fascin dilutions to generate samples with final concentrations given above, and a KSA concentration of 200 \si{\nano\molar}. The samples had fascin concentrations of 0.0, 0.5, 0.75, 1.0, 1.5, and 2.0 \si{\micro\molar}, respectively. The 0.5, 0.75, and 1.5 \si{\micro\molar} samples are shown in Figs. 2 and 3 in the main text, while all are shown in Supplementary Fig. 2. \\

\textit{KSA dilution series:} First, G-actin and fascin were diluted in G-buffer to concentrations of 15.0 and 7.5 \si{\micro\molar}, respectively. KSA was diluted in M2B to concentrations of 110, 270, 540 and 940 \si{\nano\molar}. A mixture of all components except KSA was prepared. Finally, 10 \si{\micro\liter} of this mixture was mixed with 3.6 \si{\micro\liter} of each KSA dilution to create the final samples. The fascin concentration in these samples was 1.0 \si{\micro\molar}, and the KSA concentrations were 30, 70, 140, and 250 \si{\nano\molar}. \\

In all experiments, the sample chamber consisted of two acrylamide-coated coverslips separated by Parafilm strips of thickness $\sim$ 0.12 \si{\milli\meter}~\cite{lau_condensation_2009}.This resulted in chambers of length 18.0 \si{\milli\meter}, height 0.12 \si{\milli\meter}, and variable width 4.0 \si{\milli\meter}. Prior to sample loading, chambers were incubated with a 3\% Pluronic solution for 10 minutes to prevent protein from sticking to the Parafilm walls. The chambers were subsequently rinsed with DI water and dried. The final mixture was loaded into sample chambers, sealed with 5-minute epoxy, and incubated for 1 hour at room temperature for actin to polymerize. Subsequently, the sample was mounted on the microscope and exposed to UV light for one minute to uncage the ATP. \\

\subsection{Image acquisition}

\textit{Fascin concentration sweep}: Before and after images were acquired using a spinning disk confocal (X-Light V2, CrestOPtics) and a Photometrics Prime95B sCMOS camera, with a 40X water immersion objective (NA 1.15). A z-step of 0.275 \si{\micro\meter} was used to match the 2D pixel size. The images of the final network structure were taken 22 hours after those of the initial structure. Time-series images were acquired using a widefield epifluorescence microscopy Ti2 microscope with an Andor Zyla camera and a 4X air objective (NA 0.20). The time step was 15 seconds per frame. \\

\textit{KSA concentration sweep}: Confocal images were acquired using a spinning disk confocal, a Photometrics Prime camera, and a 20X water immersion objective (NA 0.95). The 2D pixel size and z-step were 1.1 \si{\micro\meter}. A timestep of 19s was used to image the 70 \si{\nano\molar} and 250 \si{\nano\molar} KSA samples at early times. Post-activity samples were imaged after 22 hours. \\

\subsection{Image analysis}
\textit{3D renderings of actin networks (Figs. 2, 4):} A binary mask of the network structure was applied to remove low-intensity voxels. For the networks in Fig. 4, the surviving voxels were colored by height. The 3D images were then rendered in Imaris using the 'blend' mode. \\

\textit{Pore size analysis (Figs. 2, 4):} 2D actin images were created via maximum-intensity z-projection of confocal 3D images. This 2D image was then binarized using Ilastik pixel classification. A distance transform was performed on the binary actin image. Pixels that were local maxima of the distance transform were identified as pores with a radius corresponding to the local maximum value. An algorithm for removing overlapping pores (keeping the larger pore each time) was implemented. The 2D areas of the remaining pores were then binned to generate a histogram. \\

\textit{Intensity coefficient of variation (Figs. 3,5):} In each frame of the image sequence, the non-sample regions of the image were cropped out. Then, the standard deviation and mean of the fluorescence intensity were computed in this cropped field of view. \\

\textit{Velocity field and velocity correlation length (Fig. 3):} The velocity field was computed using PIVLab, MATLAB-based software. The normalized velocity field autocorrelation was computed using a convolution function in Python. The radial correlation length was defined as the distance at which the radially averaged 2D cross-correlation first fell below 1/e. For oscillating membranes, the correlation length drops when the membrane reverses direction. To remove these dips, correlation lengths were smoothed using both rolling median and rolling mean over a window of 40 frames (10 minutes). \\

\textit{Membrane thickness (Figs. 4,5):} An algorithm was implemented to extract the membrane midplane surface and thickness~\cite{berezney_active_2026}. Briefly, confocal stacks were binarized using hysteretic thresholding, then the thresholded actin fluorescence intensity was convolved with a 3D Gaussian of width $2 \sigma$. The local height of the membrane was then calculated as the weighted average $\sum z I_s / \sum I_s$ over a volume $(\sigma, \sigma, L_z)$ centered at $(x, y)$, where $I_s$ is the smoothed intensity field. The thickness of the membrane at that position was defined as 4 standard deviations of the distribution $I(x, y, z)$ along the local normal to the height field. \\

\textit{Nematic Q-tensor calculation (Fig. 5):} A skeletonized image of the actin and microtubule networks was generated with Ilastik. The local filament orientation was estimated from the image using the structure tensor to generate a director field  $\mathbf{n}(\mathbf{r}) = (n_x(\mathbf{r}), n_y(\mathbf{r}))$. The molecular field is computed as $H_{ij}(\mathbf{r}) = n_i(\mathbf{r})n_j(\mathbf{r}) - \frac{1}{2}\delta_{ij}$ and averaged over a circular neighborhood to obtain a coarse-grained nematic field $Q_{ij}(\mathbf{r})$. The cross-correlation between the resulting $Q$-tensor field and a perfectly aligned reference state oriented along the $x$-axis, 

\begin{equation*}
Q_{x-aligned} \equiv \begin{pmatrix} \frac12 & 0\\ 0 & -\frac12 \end{pmatrix}
\end{equation*}

can be computed using the tensor inner product.

\onecolumngrid
\setcounter{figure}{0}
\renewcommand{\thefigure}{S\arabic{figure}}

\section{Supplementary Figures}

\begin{figure}[H]
    \centering
    \includegraphics[width=0.8\textwidth]
    {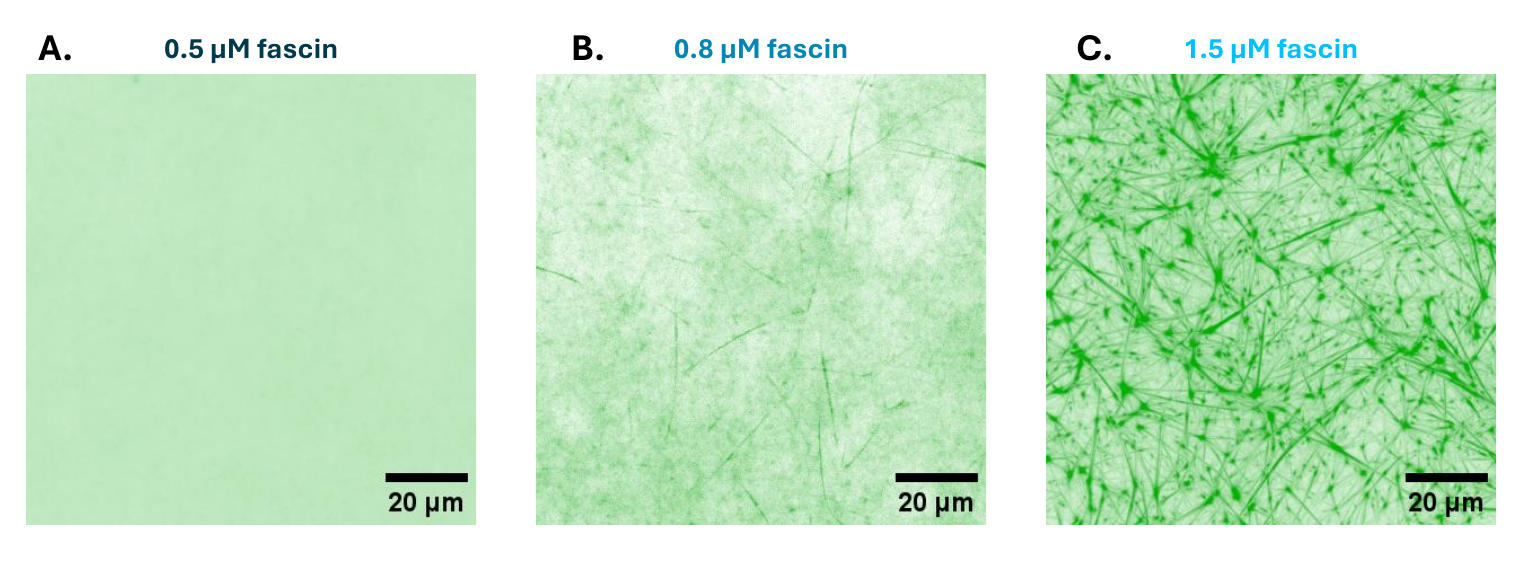}
    \caption{Zoomed in view of initial conditions of the samples from the fascin concentration sweep. Same samples as shown in main text Fig. 2A-C. (A) 0.5 \si{\micro\molar} fascin. (B) 0.8 \si{\micro\molar} fascin. (C) 1.5 \si{\micro\molar} fascin.}
    \label{fig:supp-fig-1}
\end{figure} 

\begin{figure}[H]
    \centering
    \includegraphics[width=0.8\textwidth]
    {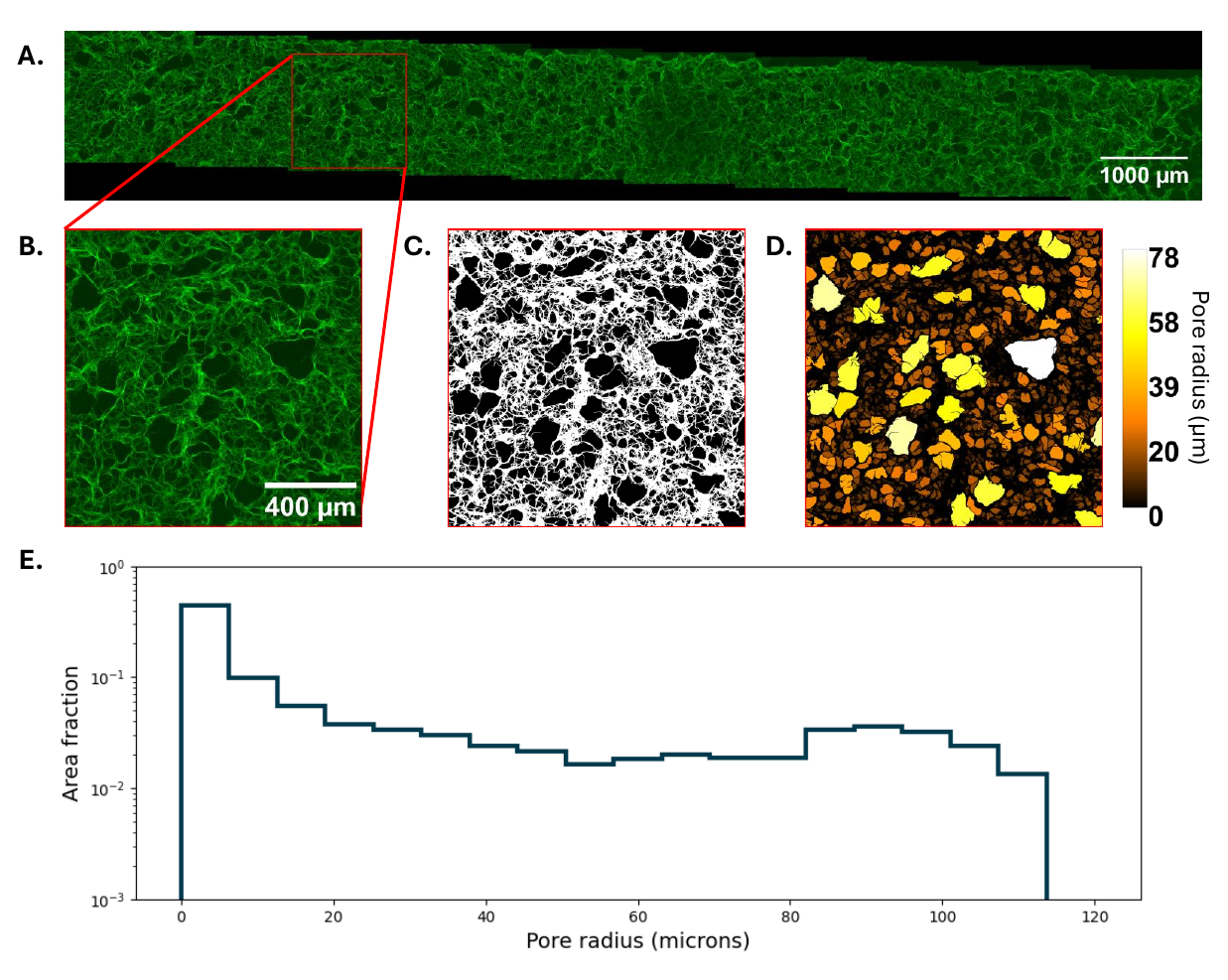}
    \caption{Pore size distribution over a wide field of view at low fascin concentration (2.4 \si{\micro\molar} actin, 1.2 \si{\micro\molar} fascin--materials are from a different stock than those in the main text, so absolute concentrations should not be compared with those in the main text). (A) Image of the entire channel generated by stitching together 40 frames acquired using a 40X water immersion objective (NA 1.15), each 370 \si{\micro\meter} $\times$ 370 \si{\micro\meter}. (B) Zoomed-in region of the stitched image. (C) Binarized network in the zoomed-in region. (D) Zoomed-in region with pores colored by radius. (E) Pore size distribution over the entire field of view shown in (A).}
    \label{fig:supp-fig-2}
\end{figure} 

\begin{figure}[H]
    \centering
    \includegraphics[width=0.5\textwidth]
    {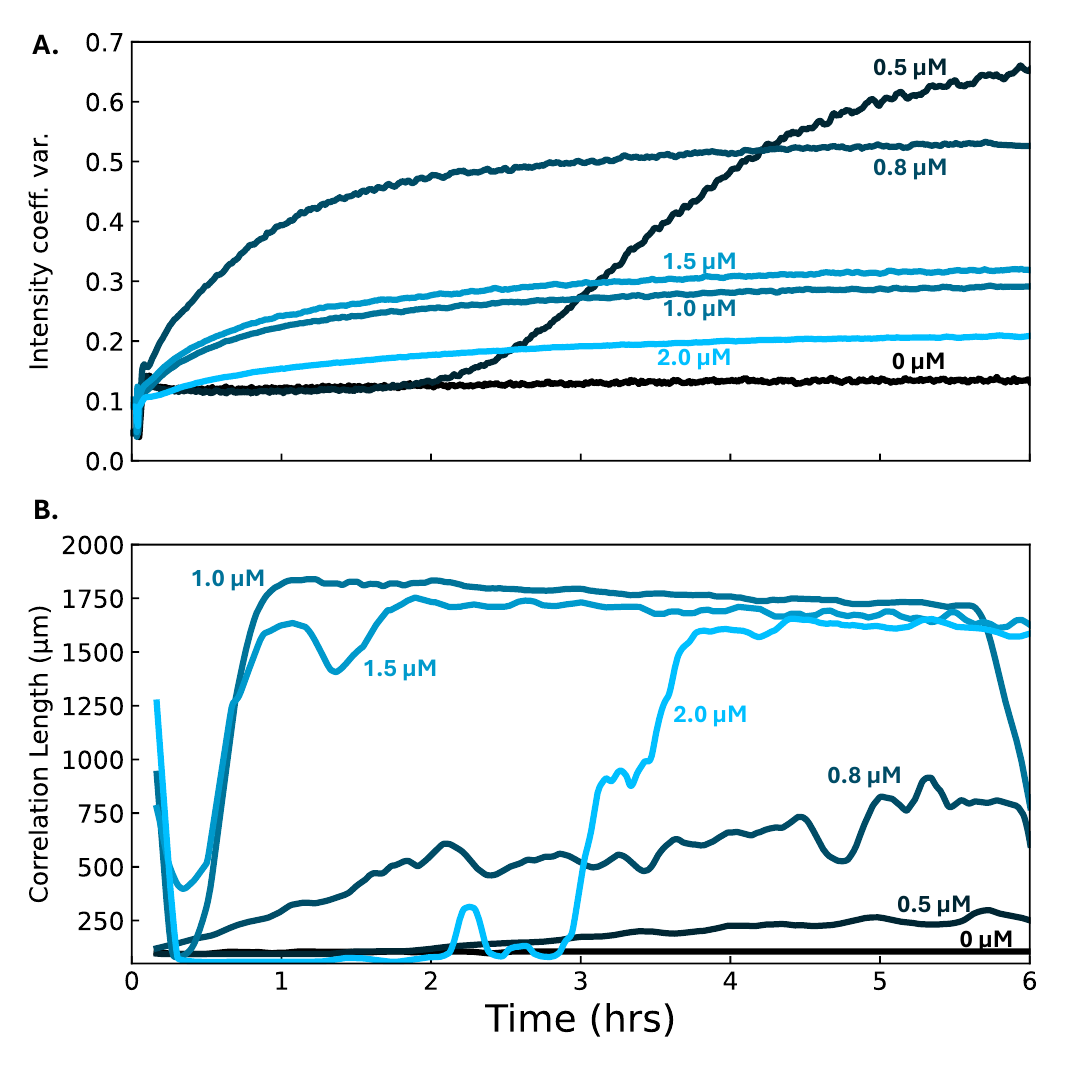}
    \caption{Fascin-controlled coarsening and coordinated dynamics. (A) Intensity coefficient of variation (standard deviation divided by mean) at all fascin concentrations. (B) Velocity-velocity correlation length at all fascin concentrations.}
    \label{fig:supp-fig-3}
\end{figure} 

\begin{figure}[H]
    \centering
    \includegraphics[width=0.8\textwidth]
    {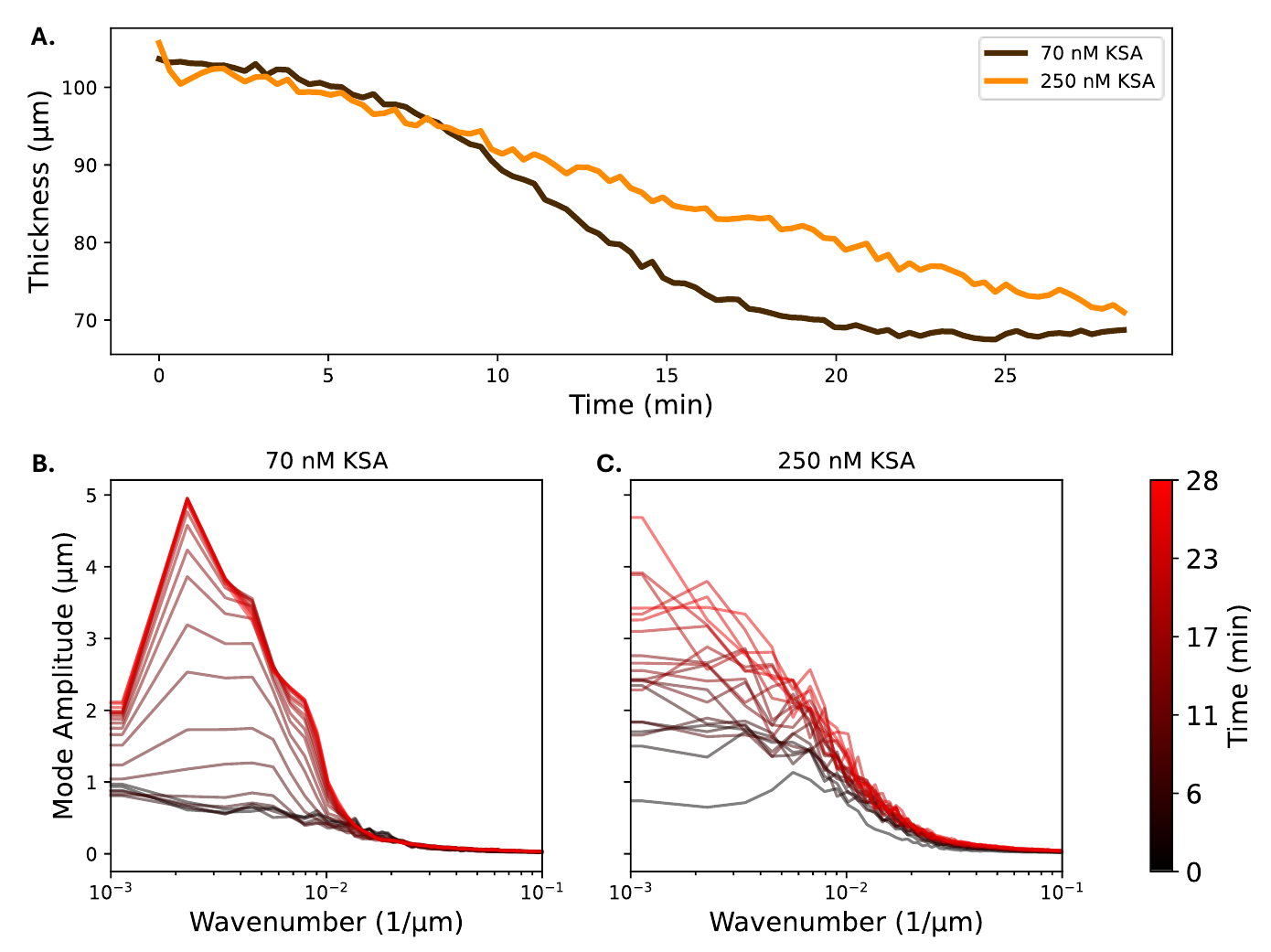}
    \caption{KSA-controlled contraction and midplane curvature. (A) Membrane thickness over time for 70 \si{\nano\molar} and 250 \si{\nano\molar} KSA samples, respectively. (B) Power spectra of the midplane height field $h(x)$ averaged across y-positions at different time points for 70 \si{\nano\molar} KSA. (C) Same for 250 \si{\nano\molar} KSA.}
    \label{fig:supp-fig-4}
\end{figure}

\section{Supplementary Video Captions}

\textbf{Supplementary Video 1: Fascin-controlled coarsening and oscillatory dynamics.} Fascin sweep samples from Fig. 3 labeled by fascin concentration (black text; 2 \si{\micro\molar} actin). \\

\textbf{Supplementary Video 2: KSA-controlled early-time dynamics}. KSA sweep samples from Fig. 5. Upper left: 70 \si{\nano\molar} KSA, xy-slice generated by maximum intensity projection over 4 z-slices (4.4 \si{\micro\meter}). Lower left: 70 \si{\nano\molar} KSA, xz-slice generated by maximum intensity projection over 4 y-slices. Upper right: 250 \si{\nano\molar} KSA, xy-slice. Lower right: 250 \si{\nano\molar} KSA, xz-slice. Red lines in the xy-slice indicate the range of y-slices over which the xz-slice is projected; red lines in the xz-slice indicate the range of z-slices over which the xy-slice is projected. \\

\textbf{Supplementary Video 3: Early-time re-orientation dynamics controlled by KSA concentration.} KSA sweep samples from Fig. 5 and Supp Vid. 2 colored by the local orientation field computed from the structure tensor. Upper left: 70 \si{\nano\molar} KSA, MT. Upper right: 70 \si{\nano\molar} KSA, actin. Lower left: 250 \si{\nano\molar} KSA, MT. Lower right: 250 \si{\nano\molar} KSA, actin. \\

\textbf{Supplementary Video: 4: Network height patterning and fluctuations.} KSA sweep samples colored by midplane height field relative to initial height field. Left: 70 \si{\nano\molar} KSA. Right: 250 \si{\nano\molar} KSA. \\

\bibliography{references-final-arxiv}

\end{document}